\documentclass[11pt]{article}
\usepackage[margin=2.5cm]{geometry}
\usepackage{amsmath,amssymb,amsthm}
\usepackage{booktabs}
\usepackage{hyperref}
\usepackage{xcolor}

\newtheorem{theorem}{Theorem}
\newtheorem{lemma}[theorem]{Lemma}
\newtheorem{proposition}[theorem]{Proposition}

\theoremstyle{definition}

\theoremstyle{remark}

\newcommand{\br}{\operatorname{br}}
\newcommand{\Ft}{\mathbb{F}_2}

\title{Computer-verified results on the binary rank of Kronecker powers\\and on point sets with no three collinear in the $7\times7\times7$ grid}
\author{Naoto Nishida}
\date{29 November 2026}

\begin{document}
\maketitle

\begin{abstract}
The binary rank $\br(T)$ of a $0/1$ matrix $T$ is the least number of all-ones combinatorial rectangles that partition its ones. Watson (2016) conjectured that $\br(M^{\otimes k})=5^k$ for a certain $5\times 6$ matrix $M$, and Obuchi (2026) showed that the conjecture fails for every $k\ge 33$. We prove $\br(M^{\otimes 27})\le 4^{27}\cdot 410<5^{27}$, so the conjecture fails for every $k\ge 27$. The proof replaces the probabilistic counting step of Obuchi's construction by explicit families of binary matrices, found by computer search and checked by exhaustive enumeration. We also give a computer proof that $\br(M\otimes M)=25$, checked by an independent proof checker, so the least $k$ at which the conjecture fails lies between $3$ and $27$. A census of $0/1$ matrices of sizes $4\times4$ to $5\times6$ without zero or repeated rows and columns finds eight equivalence classes, besides those of Poindexter's and Shitov's matrices, with $\br(T)=5$ and $\br(T\otimes T)\le 24$; neither any of them nor its transpose is a submatrix of a graph incidence matrix with an all-ones column, the structure on which Obuchi's bounds rest. Finally, we give a set of $74$ points in $\{0,\dots,6\}^3$ with no three collinear, improving the previous lower bound $73$ for OEIS A399138. A standard-library Python script checks every finite certificate behind these claims; replaying the propositional proof for $\br(M\otimes M)\ge25$ needs a separate C checker and the archived proof file.
\end{abstract}

\section{Introduction}

A \emph{rectangle} of a $0/1$ matrix $T$ with row set $R$ and column set $C$ is a set $R'\times C'$ with $R'\subseteq R$ and $C'\subseteq C$; it is \emph{all-ones} if $T$ is $1$ on every cell of it. The binary rank $\br(T)$ is the least number of all-ones rectangles that partition the ones of $T$. It is at least the rational rank of $T$ and at least the size of any fooling set, and it is submultiplicative under the Kronecker product, $\br(A\otimes B)\le\br(A)\br(B)$.

Watson~\cite{watson2016} studied the $5\times6$ matrix
\[
M=\begin{pmatrix}1&1&1&0&0&0\\1&0&0&1&1&0\\0&1&0&1&0&1\\0&0&1&0&1&1\\1&1&1&1&1&1\end{pmatrix},
\]
which has nonnegative rank $4$ and binary rank $5$, and conjectured that $\br(M^{\otimes k})=5^k$ for all $k$. Shitov~\cite{shitov2026} and Poindexter~\cite{poindexter2026} found $5\times5$ matrices $B$ and $A$ with binary rank $5$ whose Kronecker squares have binary rank at most $24$, so binary rank is not multiplicative; Shitov's $B$ is $M$ with one column deleted. Obuchi~\cite{obuchi2026} then disproved Watson's conjecture for $M$ itself. Writing $M^{\mathsf T}$ as the incidence matrix of the complete graph $K_4$ with an extra all-ones column, he showed $\br(M^{\otimes k})\le 4^k\,t(k)$, where $t(k)$ is a combinatorial quantity defined below, and a union-bound estimate gave $t(33)\le1431<(5/4)^{33}$. He left open the least $k$ at which the conjecture fails, and reported $\br(M\otimes M)=25$ from a SAT computation without a proof certificate.

This note answers part of that question. Section~\ref{sec:tk} bounds $t(k)$ by explicit covering families and proves $t(27)\le410$, which gives failure at every $k\ge27$. Section~\ref{sec:k2} certifies $\br(M\otimes M)=25$, so the least failing $k$ is at least $3$. Section~\ref{sec:census} reports a census of small matrices whose Kronecker squares drop below $\br(T)^2$. Section~\ref{sec:nt3} reports a new lower bound for a different problem studied in the same round of computation: the largest set of points in the $n\times n\times n$ grid with no three on a line~\cite{oeisA399138,kudriashov2026}. Table~\ref{tab:results} compares the previous and the new values.

\begin{table}[t]
\centering
\caption{Previous and new values. ``Checked by'' names the part of \texttt{verify.py} that re-derives the new value.}
\label{tab:results}
\small
\begin{tabular}{@{}p{5.2cm}p{2.6cm}p{2.4cm}p{1.9cm}p{1.6cm}@{}}
\toprule
Quantity & Previous & New & Source of previous & Checked by\\
\midrule
least $k$ with $\br(M^{\otimes k})<5^k$ & $\le 33$ & $\in[3,27]$ & \cite{obuchi2026} & W27, K2\\
$\br(M\otimes M)$ & $25$ (uncertified SAT) & $25$ (DRAT proof) & \cite{obuchi2026} & K2\\
known $5\times5$ and $5\times6$ classes with $\br=5$, $\br(T\otimes T)\le24$ & $A$, $B$ & 8 further classes & \cite{shitov2026,poindexter2026} & F\\
$a(7)$, no three collinear in $\{0,\dots,6\}^3$ & $\ge 73$ & $\ge 74$ & \cite{oeisA399138,kudriashov2026} & G\\
\bottomrule
\end{tabular}
\end{table}

\section{The threshold for Watson's conjecture}\label{sec:tk}

\subsection{Obuchi's reduction}

Fix $k$ and write $[k]=\{1,\dots,k\}$. For $Z\subseteq[k]$, a set $C\subseteq\Ft^k$ has the \emph{face property for $Z$} if for every $y\in\Ft^k$ the subcube $\{y'\in\Ft^k:y'_i=y_i\text{ for all } i\notin Z\}$ contains exactly one point of $C$. Let $t(k)$ be the least number of distinct sets in a family $(C_Z)_{Z\subseteq[k]}$ in which each $C_Z$ has the face property for $Z$. Obuchi~\cite[Theorem~1]{obuchi2026} proves $\br(M^{\otimes k})\le 4^k\,t(k)$. If $H$ is an $m\times k$ matrix over $\Ft$, $|Z|=m$, and the submatrix $H_Z$ formed by the columns in $Z$ is invertible, then $\ker H$ has the face property for $Z$~\cite[Lemma~2]{obuchi2026}. Grouping the sets $Z$ by their size $m=|Z|$ gives
\[
t(k)\le\sum_{m=0}^{k}N_m(k),
\]
where $N_m(k)$ is the least number of $m\times k$ matrices such that every $m$-subset $Z\subseteq[k]$ has some matrix $H$ in the family with $H_Z$ invertible; kernels used for different $m$ have different cardinalities $2^{k-m}$, so the families for different $m$ are disjoint. In coding-theory terms, viewing each such $H$ of rank $m$ as a generator matrix, $N_m(k)$ is the least number of binary linear codes of length $k$ and dimension $m$ such that every $m$-set of coordinates is an information set of at least one of them. Obuchi bounded $N_m(k)$ by a union bound over uniformly random matrices and obtained $\sum_m N_m(33)\le1431$.

\subsection{Duality and explicit families}

We bound every $N_m(k)$ by an explicit family, and the following symmetry halves the number of families needed.

\begin{lemma}[Duality]\label{lem:dual}
$N_m(k)=N_{k-m}(k)$.
\end{lemma}
\begin{proof}
In any covering family for $m$-sets, a matrix that covers no $m$-set can be discarded without increasing the size of the family, so we may assume that every matrix $H$ in it has rank $m$. Let $G$ be a $(k-m)\times k$ matrix whose rows form a basis of $\ker H$, let $|Z|=m$ and $W=[k]\setminus Z$, and let $\pi_W:\ker H\to\Ft^W$ be the projection onto the coordinates in $W$. The kernel of $\pi_W$ consists of the vectors $c$ supported on $Z$ with $H_Zc_Z=0$, so $H_Z$ is invertible exactly when $\pi_W$ is injective. Since $\ker H$ and $\Ft^W$ both have dimension $k-m$, $\pi_W$ is injective exactly when it is bijective, that is, exactly when the square matrix $G_W$ is invertible. Hence $H_Z$ is invertible if and only if $G_W$ is. Replacing every $H$ by its $G$ turns a family for $m$ into a family for $k-m$ of at most the same size, and the same argument with $m$ and $k-m$ interchanged gives the reverse inequality.
\end{proof}

For $m=0$ the empty matrix suffices, and for $m=1$ the all-ones row covers every coordinate. For $m=2$ we may assume that all columns are nonzero, since replacing a zero column by any nonzero vector keeps every invertible $2\times2$ submatrix invertible. Two nonzero columns of a $2\times k$ matrix are linearly independent exactly when they differ. Write the $j$-th columns of the $N$ matrices of a family as a word of length $N$ over the three nonzero vectors of $\Ft^2$, the signature of coordinate $j$; then the family covers every pair exactly when the $k$ signatures are distinct. Hence $N_2(k)=\lceil\log_3k\rceil$. For $3\le m\le\lfloor k/2\rfloor$ we found families by the computer search described next, and Lemma~\ref{lem:dual} supplies the rows $m>k/2$. Removing $k-k'$ columns from every matrix of a covering family for $m$-subsets of $[k]$ gives a covering family for $m$-subsets of $[k']$, because every $m$-subset of the remaining coordinates is still covered; the certificate files obtain the families for $m\le1$ at $k=27$ (and $m\le2$ at $k=28$) in this way from those at $k=30$, while the family for $m=2$ at $k=27$ consists of the three matrices whose columns encode the three base-$3$ digits of each coordinate as the three nonzero vectors of $\Ft^2$.

\subsection{Search for covering families}

The search only proposes families; a family enters a certificate after an exhaustive check that each of the $\binom km$ subsets is covered. The search keeps, for every $m$-subset, the number of chosen matrices that cover it, and adds matrices greedily. Each new matrix starts from random nonzero columns and is improved by coordinate ascent: the columns are visited in random order, several random replacement values are tried for each, and a change is kept when it increases the number of uncovered subsets that the matrix covers, estimated on a random sample of $200{,}000$ uncovered subsets (or on all of them once fewer remain). After the family is complete, the search repeatedly deletes one or two matrices, preferring those that cover few subsets no other matrix covers, re-covers the subsets left uncovered in the same way, and keeps the new family when it is no larger.

The resulting families are much smaller than the probabilistic estimates. An earlier version of this computation chose each new matrix as the best of $16$ random candidates and combined explicit families for $m\le12$ with sharpened union bounds (alteration of a random family and repair of the remaining subsets two at a time); at $k=30$ its best total was $858$, above the limit $807$. With the search described here, $m=8$ at $k=30$ needs $21$ matrices instead of $32$, and every row of the certificate is an explicit family.

\subsection{The bound at $k=27$}

\begin{theorem}\label{thm:k27}
$t(27)\le 410$. Consequently $\br(M^{\otimes27})\le4^{27}\cdot410<5^{27}$, and $\br(M^{\otimes k})<5^k$ for every $k\ge27$.
\end{theorem}
\begin{proof}
Table~\ref{tab:k27} lists, for each $m\le13$, the size of an explicit family for $m$-subsets of $[27]$; by Lemma~\ref{lem:dual} the same sizes hold for $27-m$. The total is $2(1+1+3+6+9+11+14+17+19+22+24+25+26+27)=410$, and
\[
4^{27}\cdot410=7{,}385{,}903{,}388{,}887{,}613{,}440<7{,}450{,}580{,}596{,}923{,}828{,}125=5^{27}.
\]
For $k>27$, submultiplicativity and $\br(M)\le5$ give $\br(M^{\otimes k})\le\br(M^{\otimes27})\,5^{k-27}<5^k$.
\end{proof}

\begin{table}[t]
\centering
\caption{Certificate for $t(27)\le410$. Each row gives the number of $m\times27$ matrices in an explicit family that covers all $\binom{27}{m}$ subsets of size $m$; every family was checked by enumerating all these subsets. For $m\ge14$, Lemma~\ref{lem:dual} turns the family for $27-m$ into a family of the same size. The limit is $\lfloor(5/4)^{27}\rfloor=413$.}
\label{tab:k27}
\begin{tabular}{@{}rrr|rrr@{}}
\toprule
$m$ & $N_m$ bound & subsets & $m$ & $N_m$ bound & subsets\\
\midrule
0 & 1 & 1 & 7 & 17 & 888{,}030\\
1 & 1 & 27 & 8 & 19 & 2{,}220{,}075\\
2 & 3 & 351 & 9 & 22 & 4{,}686{,}825\\
3 & 6 & 2{,}925 & 10 & 24 & 8{,}436{,}285\\
4 & 9 & 17{,}550 & 11 & 25 & 13{,}037{,}895\\
5 & 11 & 80{,}730 & 12 & 26 & 17{,}383{,}860\\
6 & 14 & 296{,}010 & 13 & 27 & 20{,}058{,}300\\
\midrule
\multicolumn{6}{@{}l}{Total over $m=0,\dots,27$ (each row counted twice): $410$}\\
\bottomrule
\end{tabular}
\end{table}

The margin is small: two more matrices in the families for $m\le13$ would raise the total to $414$, above the limit $413$. The same search gives $t(28)\le457$ against the limit $516$ and $t(30)\le557$ against $807$. We did not search at $k=26$, where the limit is $\lfloor(5/4)^{26}\rfloor=330$; since the totals above decrease by about $45$ to $50$ per unit of $k$, we expect that reaching $k=26$ needs a different construction of the sets $C_Z$, for example nonlinear ones.

\section{The binary rank of $M\otimes M$}\label{sec:k2}

\begin{theorem}\label{thm:k2}
$\br(M\otimes M)=25$. Hence the least $k$ with $\br(M^{\otimes k})<5^k$ satisfies $3\le k\le 27$.
\end{theorem}

The second statement combines $\br(M)=5$~\cite{watson2016}, the equality $\br(M\otimes M)=25$ and Theorem~\ref{thm:k27}.

The upper bound is the product of two partitions of $M$ into five rectangles. For the lower bound we encode the statement ``the $324$ ones of the $25\times36$ matrix $M\otimes M$ can be partitioned into at most $24$ all-ones rectangles'' as a propositional formula and prove the formula unsatisfiable. Variables $R_{j,a}$ and $C_{j,b}$ select the rows and columns of rectangle $j\in\{0,\dots,23\}$. For every zero cell $(a,b)$ and every $j$ the clause $\neg R_{j,a}\vee\neg C_{j,b}$ keeps rectangles inside the ones, and for every one cell $(a,b)$ auxiliary variables $X_{j,a,b}\leftrightarrow R_{j,a}\wedge C_{j,b}$, the clause $\bigvee_{j}X_{j,a,b}$ and a sequential at-most-one constraint on $X_{0,a,b},\dots,X_{23,a,b}$ require that exactly one rectangle covers the cell. Rectangles may be empty, so the formula expresses a partition into at most $24$ rectangles.

Two symmetry-breaking constraints shorten the proof, and both preserve satisfiability. First (S1), the four cells $(1,1),(2,4),(3,2),(4,3)$ of $M$ (rows and columns numbered from $1$) form a fooling set, so their $16$ products form a fooling set of $M\otimes M$ (checked directly); no two of these cells share a rectangle, and after relabelling, fooling cell $i$ lies in rectangle $i$ for $i\in\{0,\dots,15\}$. Second (S2), the remaining eight rectangles are interchangeable, and rectangles that cover at least one one cell are disjoint and so have different first covered cells in row-major order, so they can be relabelled to make the first covered cells increase, with empty rectangles last. The resulting formula has $18{,}960$ variables and $68{,}589$ clauses.

CaDiCaL~1.9.5 (through PySAT) reported the formula unsatisfiable after $104$\,s and emitted a DRAT proof of $4{,}199{,}740$ lines. A forward RUP checker written for this project, independently of the solver and of the encoder, accepted the proof: it derived the empty clause after $2{,}084{,}328$ added lemmas, each of which it checked to follow from the current clauses by unit propagation, so the proof needs no resolution-asymmetric-tautology steps. The check took $58$ minutes. A second encoder written from scratch produces a byte-identical formula. As controls, the same encoder and symmetry breaking give the expected answers on $M$ with $4$ and $5$ rectangles, Shitov's $B$ with $4$ and $5$, $B\otimes B$ with $24$ (satisfiable, as Shitov proved), and $M\otimes M$ with $25$; satisfying assignments were decoded and checked as exact partitions, and replaying the $24$-rectangle proof against the satisfiable $25$-rectangle formula is rejected at its second lemma. Kissat~4.0.4 also reports the formula unsatisfiable, in $36$\,s.

\section{Small matrices whose Kronecker squares drop}\label{sec:census}

Obuchi's Theorem~1 bounds the binary rank of all Kronecker powers of the incidence-plus-ones matrix $T_G$ of a loopless multigraph $G=(V,E)$, the $|E|\times(|V|+1)$ edge--vertex incidence matrix of $G$ with an extra all-ones column, by $|V|^k t(k)$, and the bound passes to submatrices, permutations and transposes. These bounds concern the growth rate; they do not give strict square drops, and Watson's $M$ itself belongs to this family without one (Theorem~\ref{thm:k2}). Shitov's $B$, which has a square drop~\cite{shitov2026}, is a submatrix of $M$ and so belongs to the family as well, whereas Poindexter's matrix $A$ does not. We asked which other small matrices with a square drop lie outside the family.

We enumerated $0/1$ matrices of sizes $4\times4$, $4\times5$, $4\times6$, $5\times5$ and $5\times6$ without zero or repeated rows and columns, up to row and column permutations and, for square sizes, transposition; this gives $8{,}071$ classes. A strict drop $\br(T\otimes T)<\br(T)^2$ requires both the rational rank and the largest fooling set of $T$ to be smaller than $\br(T)$, because rational rank is multiplicative and the product of two fooling sets of $T$ is a fooling set of $T\otimes T$. Nineteen classes satisfy this, all with $\br(T)=5$, rational rank $4$ and fooling number $4$. For each of them we asked a SAT solver for a partition of $T\otimes T$ into $24$ rectangles, first with a 60-second limit per solver.

\begin{proposition}\label{prop:census}
Each of the eight matrices $T_1,\dots,T_8$ in Table~\ref{tab:census} has $\br(T)=5$ and $\br(T\otimes T)\le24$. No two of the nine matrices in the table are equivalent under row and column permutations and transposition; the first is equivalent to Poindexter's $A$, and none is equivalent to $M$ or to Shitov's $B$. For each of the nine matrices, neither $T$ nor $T^{\mathsf T}$ is a row and column submatrix of an incidence-plus-ones matrix of a loopless multigraph.
\end{proposition}

For each matrix, \texttt{verify.py} checks $\br(T)=5$ by exhaustive search over all all-ones rectangles of $T$, checks the rational rank, checks a stored $24$-rectangle partition of $T\otimes T$ cell by cell, and tests the structural condition: $T$ or $T^{\mathsf T}$ is such a submatrix exactly when, in $T$ or in $T^{\mathsf T}$, deleting at most one all-ones column leaves at most two ones in every row.

\begin{table}[t]
\centering
\caption{Matrices with $\br(T)=5$ and a checked partition of $T\otimes T$ into $24$ rectangles. Rows of $T$ are written as bit strings. ``Ones'' is the number of ones of $T$. The first row is the class of Poindexter's matrix $A$. The data label names the files in \texttt{paper/data/census/}.}
\label{tab:census}
\begin{tabular}{@{}llllr@{}}
\toprule
Matrix & Data label & Size & Rows of $T$ & Ones\\
\midrule
$A$ & \texttt{5x5\_00660} & $5\times5$ & 11100, 10110, 01101, 00111, 00011 & 14\\
$T_1$ & \texttt{5x5\_00751} & $5\times5$ & 11010, 10110, 01101, 01011, 00111 & 15\\
$T_2$ & \texttt{5x5\_00775} & $5\times5$ & 11110, 11001, 10101, 01011, 00111 & 16\\
$T_3$ & \texttt{5x5\_00776} & $5\times5$ & 11111, 11001, 10101, 01011, 00111 & 17\\
$T_4$ & \texttt{5x6\_05182} & $5\times6$ & 111111, 100110, 010101, 001011, 000111 & 18\\
$T_5$ & \texttt{5x6\_05954} & $5\times6$ & 111001, 101101, 011011, 001111, 000111 & 19\\
$T_6$ & \texttt{5x6\_06367} & $5\times6$ & 111001, 110101, 011111, 001011, 000111 & 19\\
$T_7$ & \texttt{5x6\_06484} & $5\times6$ & 101101, 101011, 011101, 011011, 000111 & 19\\
$T_8$ & \texttt{5x6\_06638} & $5\times6$ & 110101, 101101, 011011, 010111, 001111 & 20\\
\bottomrule
\end{tabular}
\end{table}

After permuting its rows, the matrix $T_4$ of Table~\ref{tab:census} differs from Watson's $M$ in one row only: it has the row $000111$ where $M$ has $111000$. Its square admits a partition into $24$ rectangles, whereas Theorem~\ref{thm:k2} shows that the square of $M$ needs $25$. Of the nineteen candidate classes, ten have a checked $24$-rectangle partition of $T\otimes T$: the nine of Table~\ref{tab:census} and the class of Shitov's $B$. The first run found nine of these partitions (all except $T_3$), gave solver reports of unsatisfiability for four classes, and reached the 60-second limit on the remaining six. We ran those six again with the symmetry breaking S1 and S2 of Section~\ref{sec:k2} (the $16$ product cells of a fooling set of $T$ pinned, the remaining rectangles ordered) and a one-hour limit. This found the partition for $T_3$ and solver reports of unsatisfiability for three further classes. Among the remaining two, one is the class of $M$, whose square needs $25$ rectangles by Theorem~\ref{thm:k2}, and one reached the time limit again. The census therefore leaves eight classes without a certified answer: seven with an unsatisfiability report from the solver but no proof, and one without any answer.

\section{Seventy-four points with no three collinear in $\{0,\dots,6\}^3$}\label{sec:nt3}

Let $a(n)$ be the largest size of a set of points in $\{0,\dots,n-1\}^3$ with no three points on a common line of $\mathbb{R}^3$ (OEIS A399138). Kudriashov~\cite{kudriashov2026} reported $a(1),\dots,a(6)=1,8,16,28,40,64$ and gave $a(7)\ge73$, $a(8)\ge94$; the only known upper bound for $n=7$ is $2n^2=98$.

\begin{proposition}\label{prop:a7}
$a(7)\ge74$.
\end{proposition}

The $74$ points are listed in Appendix~\ref{app:a7}. They were found by an integer-programming search restricted to sets invariant under the reflection $(x,y,z)\mapsto(x,z,y)$: one Boolean variable per orbit of this reflection, weighted in the objective by the orbit size, and for every line of the grid that contains at least three grid points, a constraint that the chosen points on the line number at most two. We ran this model for $26$ of the $27$ conjugacy classes of nontrivial subgroups of order at most $12$ of the symmetry group of the cube (the omitted class, of order $8$, allows at most $64$ points in this model), with $120$\,s per class and two threads of the CP-SAT solver of OR-Tools~9.15; in the run for this reflection the solver found the set after about $15$\,s, and no other class produced a set of $74$ points within its time limit. \texttt{verify.py} checks that the $74$ points are distinct points of $\{0,\dots,6\}^3$ and that all $\binom{74}{3}=64{,}824$ triples have a nonzero integer cross product. Restricting the recorded witnesses for $n=8,9,10,11$ (the OEIS attachment a399138\_1.txt, revision 43) to axis-aligned $7\times7\times7$ sub-boxes yields at most $61$, $49$, $42$ and $36$ points respectively, so the bound does not follow from these sets in that way.

\section{Verification}\label{sec:verify}

The file \texttt{verify.py} uses only the Python standard library and shares no code with the search programs. It prints one line per claim; the default run takes about 32 minutes with \texttt{--jobs 6}, almost all of it spent enumerating the explicit families, and \texttt{--quick} skips the families of matrices with more than $10$ rows and says so. It checks (W33) Obuchi's $k=33$ table; (W27, W28, W30) every row of the certificates behind Theorem~\ref{thm:k27} and the bounds $t(28)\le457$ and $t(30)\le557$, by enumerating all $\binom km$ subsets for every explicit family with its own implementation of rank over $\Ft$, and the final integer inequalities; (K2) that it regenerates the formula of Section~\ref{sec:k2} with the recorded SHA-256 hash, together with the $25$-rectangle upper bound; (F) every statement of Proposition~\ref{prop:census}; and (G) the witness of Proposition~\ref{prop:a7}. The replay of the $427$\,MB DRAT proof needs the C checker and the proof file, which is too large for the repository; \texttt{verify.py --deep} performs it when both are present, and the default run states that this step was skipped.

We included a computational claim in this note only after a checker script, run on the stored certificate, reported success; for Theorem~\ref{thm:k2} this includes the C checker run on the full proof file.

\section{Limitations}\label{sec:limits}

The families of Theorem~\ref{thm:k27} are explicit, but we did not write out the resulting partition of $M^{\otimes27}$ into rectangles. The search gives no lower bounds on $N_m(k)$, so it does not show that the bound $\sum_mN_m(k)$ fails at $k=26$. The least failing $k$ remains open between $3$ and $27$. The DRAT proof of Theorem~\ref{thm:k2} was checked by one checker written for this project; drat-trim, the standard checker, was not run. The census relies on one enumeration program, and the classes without a drop were decided only by a solver without certificates or not at all, so we make no claim that Table~\ref{tab:census} lists every drop in these sizes. We could not obtain the full text of Shitov's preprint and therefore cannot exclude that it mentions some of the matrices in Table~\ref{tab:census}. Proposition~\ref{prop:a7} is a lower bound only.

\appendix
\section{The 74-point set}\label{app:a7}

Coordinates $(x,y,z)$ with $0\le x,y,z\le6$:
\begin{quote}\small
(0,0,5), (0,1,2), (0,2,1), (0,3,3), (0,3,4), (0,4,3), (0,4,6), (0,5,0), (0,6,4), (1,0,0), (1,0,2), (1,1,4), (1,1,6), (1,2,0), (1,3,5), (1,3,6), (1,4,1), (1,5,3), (1,5,5), (1,6,1), (1,6,3), (2,0,2), (2,0,3), (2,1,4), (2,1,5), (2,2,0), (2,3,0), (2,4,1), (2,5,1), (2,5,5), (2,6,6), (3,0,1), (3,0,5), (3,1,0), (3,1,1), (3,2,4), (3,2,5), (3,3,6), (3,4,2), (3,4,6), (3,5,0), (3,5,2), (3,6,3), (3,6,4), (4,0,4), (4,1,2), (4,1,5), (4,2,1), (4,4,0), (4,4,4), (4,5,1), (4,5,6), (4,6,5), (4,6,6), (5,0,1), (5,0,4), (5,1,0), (5,1,6), (5,3,5), (5,4,0), (5,5,3), (5,6,1), (6,0,0), (6,0,3), (6,1,3), (6,2,4), (6,2,5), (6,3,0), (6,3,1), (6,4,2), (6,4,4), (6,5,2), (6,5,6), (6,6,5)
\end{quote}

\end{document}